\documentclass[%
twocolumn,
superscriptaddress,
aps,
prl,
]{revtex4-2}

\usepackage{xcolor}
\usepackage{graphicx}
\usepackage{float} 
\usepackage{dcolumn}
\usepackage{bm}
\usepackage{mathtools}
\usepackage{hyperref}
\usepackage[margin=1in]{geometry}

\usepackage{amsmath}
\usepackage{rotating}
\usepackage{tabularx, booktabs}
\usepackage{multirow}
\usepackage{hhline}
\usepackage{url}
\usepackage[rightcaption]{sidecap} 

\newcommand{\gt}[1]{\textcolor{black}{#1}}  

\begin{document}
\date{\today}

\title{Methane Dissociation Facilitates Magnetic Field Generation in Ice Giants}

\author{G. Tabak}
\affiliation{Department of Mechanical Engineering, University of Rochester, Rochester, New York 14611, USA}

\author{T.-A. Suer}
\affiliation{Laboratory for Laser Energetics, Rochester, New York 14623, USA}

\author{J. R. Rygg}
\affiliation{Laboratory for Laser Energetics, Rochester, New York 14623, USA}
\affiliation{Department of Mechanical Engineering, University of Rochester, Rochester, New York 14611, USA}
\affiliation{Department of Physics and Astronomy, University of Rochester, Rochester, New York 14611, USA}

\author{M. Millot}
\affiliation{Lawrence Livermore National Laboratory, Livermore, California 94550-9234, USA}

\author{T. R. Boehly}
\affiliation{Laboratory for Laser Energetics, Rochester, New York 14623, USA}

\author{P. M. Celliers}
\affiliation{Lawrence Livermore National Laboratory, Livermore, California 94550-9234, USA}

\author{N. Dasenbrock-Gammon}
\affiliation{Department of Physics and Astronomy, University of Rochester, Rochester, New York 14611, USA}

\author{J. H. Eggert}
\affiliation{Lawrence Livermore National Laboratory, Livermore, California 94550-9234, USA}

\author{S. Hamel}
\affiliation{Lawrence Livermore National Laboratory, Livermore, California 94550-9234, USA}

\author{R. Jeanloz}
\affiliation{Department of Earth and Planetary Science, University of California Berkeley, Berkeley, CA 94720, USA}

\author{Y.-J. Kim}
\affiliation{Lawrence Livermore National Laboratory, Livermore, California 94550-9234, USA}

\author{K. Miyanishi}
\affiliation{Graduate School of Engineering, Osaka University, Suita, Osaka 565-0871, Japan}
\affiliation{RIKEN SPring-8 Center, Hyogo 679-5148, Japan}

\author{D. Murayama}
\affiliation{Graduate School of Engineering, Osaka University, Suita, Osaka 565-0871, Japan}

\author{T. Ogawa}
\affiliation{Graduate School of Engineering, Osaka University, Suita, Osaka 565-0871, Japan}

\author{N. Ozaki}
\affiliation{Graduate School of Engineering, Osaka University, Suita, Osaka 565-0871, Japan}
\affiliation{Institute of Laser Engineering, Osaka University, Suita, Osaka 565-0871, Japan}

\author{T. Sano}
\affiliation{Institute of Laser Engineering, Osaka University, Suita, Osaka 565-0871, Japan}

\author{E.~G. Blackman}
\affiliation{Department of Physics and Astronomy, University of Rochester, Rochester, New York 14611, USA}
\affiliation{Laboratory for Laser Energetics, Rochester, New York 14623, USA}

\author{G. W. Collins}
\affiliation{Laboratory for Laser Energetics, Rochester, New York 14623, USA}
\affiliation{Department of Mechanical Engineering, University of Rochester, Rochester, New York 14611, USA}
\affiliation{Department of Physics and Astronomy, University of Rochester, Rochester, New York 14611, USA}

\begin{abstract}
The multipolar magnetic fields of Uranus and Neptune are thought to be generated within a thin convecting shell of electrically conducting fluid, yet the identity of the conductor remains unresolved. Conductivity has been attributed largely to ionic transport in water and ammonia. Yet at ice-giant interior conditions, most conductive phases are superionic solids, whereas dynamo action requires bulk fluid motion. Methane is expected to be a major component of ice-giant interiors; here we report optical reflectivity and temperature measurements of shock-compressed methane spanning the pressure–temperature conditions of the ice-giant interiors, from which we derive its electrical conductivity. We observe an insulator-to-conductor transition at 70-150 GPa and 4,000-10,000 K, with the conductivity rising to metallic-like levels of several $\sim 10^{5}$ S/m — higher than that of the superionic ices, and carried by a fluid. This conductivity arises because methane dissociates, and electrons from the liberated hydrogen conduct. These results establish hydrocarbon dissociation as a dynamo-viable source of high electrical conductivity in ice giants, consistent with phase-separation models, and identify the conductivity of methane and other hydrocarbons as a key input for interior and dynamo models. 

\end{abstract}

\keywords {{Ice giants}, {methane}, {electrical conductivity} {HED Science}}

\maketitle

Voyager 2 found the magnetic fields of Uranus and Neptune to be strongly non-dipolar and non-axisymmetric \citep{ness1986magnetic}, a morphology  reproduced with a dynamo confined to a thin convecting shell above a stably stratified interior \citep{Ruzmaikin+1991,Starchenko1993,Stanley_thin_shell, stanley2006numerical}.
Any such  dynamo requires at least (i) fluid-like convection and (ii) an electrically conducting medium, which together must provide a magnetic Reynolds number ($Rm$) above a critical value.  \citep{christensen2010dynamo}. 

Fluid ionic water and ammonia are well-characterized candidates that satisfy both requirements \citep{cavazzoni_ices,Hernandez_nh3,redmer2011phase, Millot_Water_NPhys} with a $R_m$ near the critical value. At higher pressure a broad class of compounds are predicted to become superionic \citep{deVilla2023double}, raising the electrical conductivity by roughly an order of magnitude but in a solid phase of debated viscosity \citep{stixrude2021thermal,matusalem2022}. Hence, the dynamo viability of these ionically conducting materials remains sensitive to interior temperature and structure  \citep{Hernandez_nh3}.

Fluid metallic hydrogen is thought to sustain the dynamos of Jupiter and Saturn while in ice giants hydrogen is thought to be largely confined to the envelope, above the conducting region \citep{Hubbard1981}. It is not absent from these deeper interior, but rather chemically bound. Methane (CH$_{4}$) –– the simplest hydrocarbon and the dominant expected carbon carrier in these giant planet interiors \citep{atreya2020deep, malamud2024uranus} –– does not become superionic; instead, as pressure and temperature rise, it gradually liberates hydrogen \citep{Benedetti, Hirai2009,Bethkenhagen_2017_ice_giants_mixing}. The resulting fluid conducts through free electrons --- not migrating protons --- as its conductivity approaches that of metallic hydrogen. Hydrogen release of this kind is also consistent with a recent phase-separation picture, in which denser C-N-rich fluid sinks while the more buoyant hydrogen enriches a convective layer above \citep{militzer2024phase,Frost2026}. Electronic conduction in these hydrogen-bearing mixtures is thus a possibility that interior models raise but have yet to evaluate quantitatively: indeed, conductivity at interior conditions remains a key transport property missing from dynamo modeling (e.g. Ref. \citep{Bethkenhagen_2017_ice_giants_mixing}).  For methane in particular, the metallization transition has not been experimentally studied thus far, with earlier experiments limited to a semiconducting regime \cite{Nellis2001}. 

\begin{figure*}[htpbt!]
    \centering
	\centering
	\includegraphics[width=0.75\textwidth]{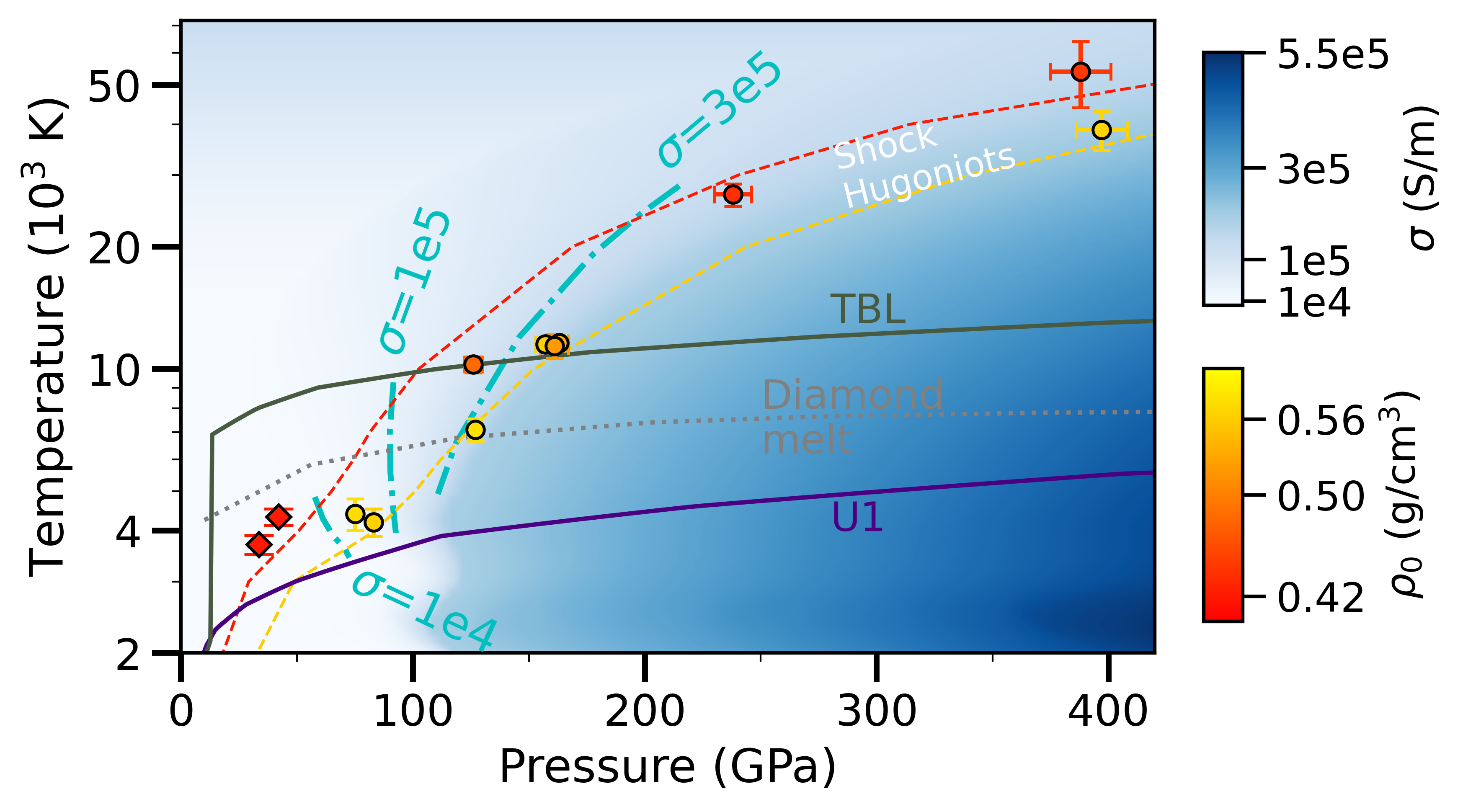} 
	\caption{\textbf{Temperature-pressure (T vs. P) diagram for methane}. The present data are shown in circles, color-coded to the initial density. Prior gas gun data at lower temperatures \cite{Radousky_nh3_ch4_synthetic_Uranus} are plotted with diamonds. The Hugoniot curves were constructed for the initial densities 0.42 and 0.56 g/cm$^3$ based on the quantum corrections to the equation of state (EOS) model of Sherman, et al. \cite{Sherman_Militzer_Methane} (dashed). The insulator-to-conductor transition, as constrained by the reflectivity measurements, is shown by the color plot and several representative contours based on the global model described in Methods. \gt{While conductivity gradually rises with increasing pressure or increasing density as in other warm dense fluids \cite{Loubeyre_H2_DAC, Celliers_He_DAC, Brygoo_quartz_2015}, as temperature increases along an isobar the density decreases, and these competing effects result in the observed shapes of the conductivity contours.} Based on these results, methane dissociates into a conducting fluid deep inside giant planets -- two end-member internal profiles for Uranus, U1 and the thermal boundary layer (TBL) (U15-III) model, are shown \cite{Nettelmann_U_N_dichotomy}).}
	\label{fig:PT}
\end{figure*} 

Here we report the first optical reflectivity and temperature measurements of dynamically compressed methane spanning the pressure–temperature conditions of Uranus and Neptune interiors (Fig. \ref{fig:PT}), from which we infer its electrical conductivity. The experiments were performed at the OMEGA 60/OMEGA EP (Laboratory for Laser Energetics, Rochester, NY, USA) and GEKKO-XII (Osaka University, Osaka, Japan) high power laser facilities. We observe an insulator-to-conductor transition at 70-150 GPa and 4,000 to 10,000 K, with the conductivity at ice-giant conditions rising to metallic-like values of $\sim 10^{5}$ S/m (Fig. \ref{fig:PT})–– two orders of magnitude higher than the ionic conductivity of the superionic ices, and carried by a fluid rather than a solid. Together with quantum-corrected equation-of-state calculations based on density-functional molecular dynamics (Methods), these results establish hydrocarbon dissociation as a dynamo-viable source of high electrical conductivity in ice giants, supplying the transport input that interior and dynamo models have lacked.

To achieve the relevant conditions, we conducted laser-driven shock experiments on methane samples pre-compressed in diamond anvil cells (DACs)\citep{Tabak_DAC_paper,Loubeyre_H2_DAC}. As the initial density increases, the temperature at a given shock density decreases \cite{Tabak_DAC_paper}, producing pressure-temperature shock states that are closer to planetary interior models \citep{Nettelmann_U_N_dichotomy, scheibe2021thermal} (Fig. \ref{fig:PT}). 
The samples were pre-compressed to a range of initial densities from 0.44 g/cm$^3$ (near the cryogenic liquid density of 0.42 g/cm$^3$) to 0.56 g/cm$^3$, corresponding to static pressures of 0.3-1 GPa. The samples were then shocked with high-power lasers to pressures up to 400 GPa and temperatures up to 50,000 K, spanning the conditions of ice giants interiors and extending to hotter states where the reflectivity and conductivity saturate. Velocity interferometry (VISAR) recorded shock front velocity and streak optical pyrometry (SOP) the self emission \cite{Celliers_VISAR, Celliers_VISAR_2023, Gregor_SOP}; both were calibrated against a quartz standard, including corrections for static pre-compression \cite{Brygoo_quartz_2015}. This approach has been previously applied to other planetary fluids \cite{Lee_Kanani_DAC_2002, Loubeyre2004, Jeanloz_DAC_PNAS, Loubeyre_H2_DAC, Eggert_He_DAC_Hug, Celliers_He_DAC, Millot_Water_NPhys, Brygoo_quartz_2015, Crandall_CO2_PRL, Crandall_CO2_POP, Kim_N2, Loubeyre_H2He_Mix, Tabak_DAC_paper} (See Methods).   

These measurements were collected simultaneously with the first pressure-density shock data on methane at pressures over 100 GPa \cite{Tabak_ch4_P_rho}, which revealed a gradual change in the shock velocity-particle velocity ($U_s$ – $U_p$) vs. $U_p$ slope at $U_p \sim 2-12$ km/s. This was attributed to methane's transformation from molecular to polymeric phases and subsequent dissociation, in accord with recent density functional theory (DFT) calculations that predict band-gap closure near 4,000 K \cite{Sherman_Militzer_Methane,Murayama_ch4}. The pyrometry reported here places the $U_s$-$U_p$ signature of dissociation along the Hugoniot curves on a temperature scale: dissociation begins near ~4,000 K and full dissociation is attained by ~10,000 K. At 4,000-10,000 K both the present temperature measurements and prior gas-gun pyrometry results \cite{Radousky_nh3_ch4_synthetic_Uranus} are discrepant from the density functional theory (DFT) equation of state (EOS) table of Sherman, et al. \citet{Sherman_Militzer_Methane}, a discrepancy discussed below.

\begin{figure}[h!tpb] 
	\centering
	\includegraphics[width=\linewidth]{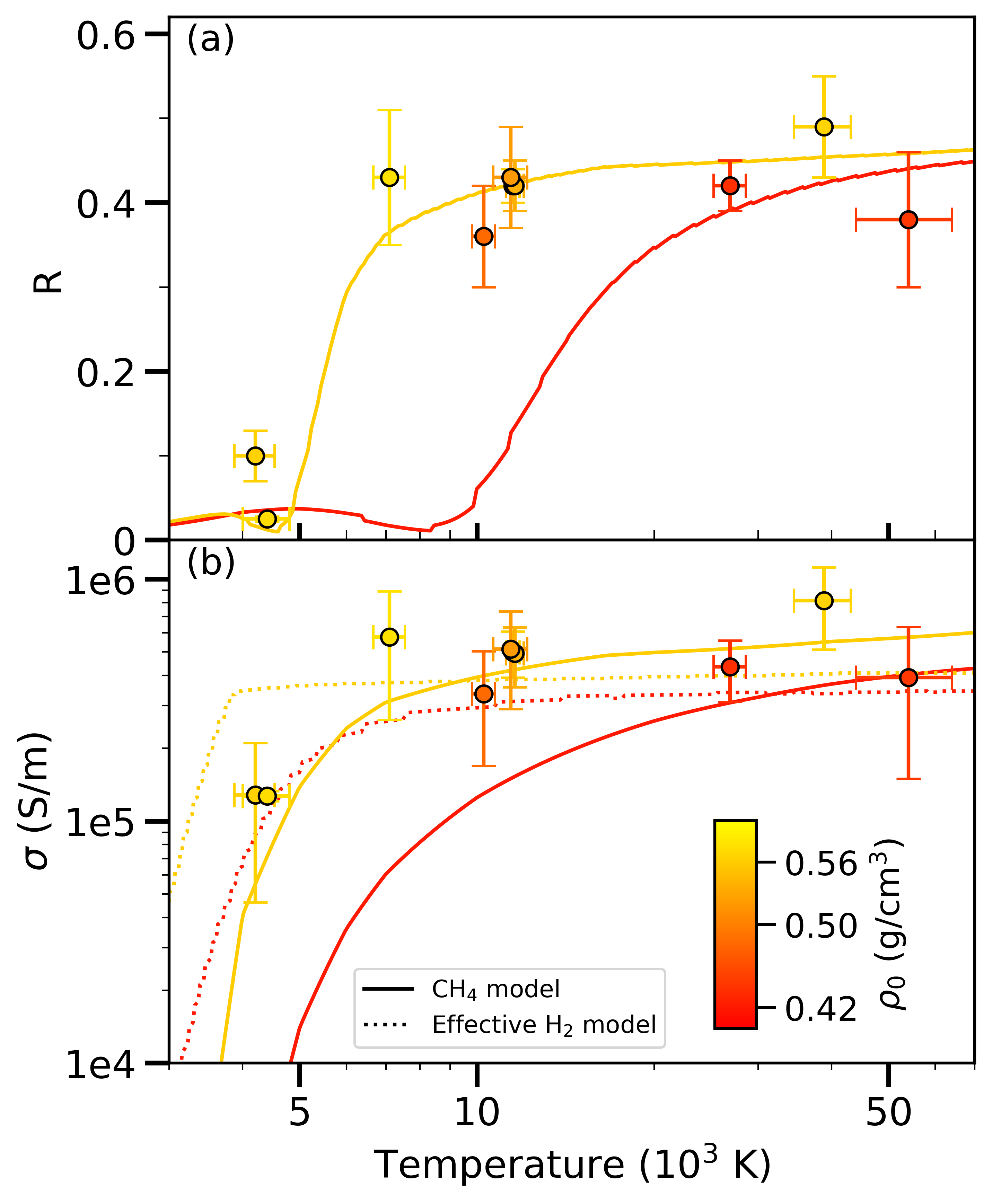}
	\caption{(a): The reflectivity of shocked methane (circles) rapidly rises and saturates between 4,000-10,000 K, revealing the insulator-to-conductor transition. The curves of Hugoniot reflectivity vs. temperature (for initial densities 0.42 and 0.56 g/cm$^3$) are based on the thermally activated global model described in the text. 
    (b) DC Conductivity of shock-compressed methane as inferred from the global model (solid curves) and individual Drude models, both fit to the measured reflectivity. The dotted curves show the DC conductivity of pure H$_2$ at the pressure-temperature conditions of the corresponding methane Hugoniot. At the lowest temperatures studied, CH$_4$ is less conducting than pure hydrogen, consistent with a gradual dissociation process where some of the hydrogen is trapped in polymeric states.} 
	\label{fig:R_cond} 
\end{figure}

The reflectivity rapidly increases above $\sim$0.01 (the VISAR detection limit) and levels out at 0.4-0.5 over 4,000-10,000 K (Figs. \ref{fig:R_cond}), coinciding with the previously reported \cite{Tabak_ch4_P_rho} Hugoniot slope change and with the onset of polymerization and dissociation predicted by the recent DFT calculations \citep{Sherman_Militzer_Methane}. These reflectivity measurements at 532 nm correspond to a high electrical conductivity of 10$^4$-10$^5$ S/m, at the level predicted by quantum molecular dynamics for these conditions \citep{Li_ch4_qmd}. With increasing initial density, both the shock density and pressure achieved at a given shock temperature increase, and the Hugoniot reflectivity-temperature curve is shifted upward. This behavior implies a metallization transition where electrical conductivity increases with both density and temperature, as observed in hydrogen and helium \cite{Loubeyre_H2_DAC, Celliers_He_DAC, Brygoo_quartz_2015}. The coincidence of conductivity onset with the predicted large-scale polymerization and dissociation \cite{Sherman_Militzer_Methane} marks where the bulk of the hydrogen is released; individual methane molecules likely begin to break down at lower temperatures, as shocked methane is electrically conducting by 3,200 K \cite{Nellis2001}.
 
The reflectivity data were fit with a global model for conductivity as a function of density and temperature (Fig. \ref{fig:PT}) as well as with individual Drude models, following prior work on similar data \citep{Celliers_water_shock, Loubeyre_H2_DAC}; both approaches are consistent and show that the saturated reflectivity of 0.4-0.5 corresponds to electrical conductivity at order $10^5$ S/m. Comparing this conductivity to that of pure hydrogen supports gradual dissociation that is essentially complete by 10,000 K, with the incrementally liberated hydrogen driving the onset of electrical conductivity. The conductivity of pure hydrogen was evaluated at the $P$–$T$ conditions of the methane Hugoniot using a similar fit to reflectivity data on pure hydrogen \citep{Loubeyre_H2_DAC, Brygoo_quartz_2015} and a recent EOS table \citep{Chabrier_2019} (see Methods). Below 5,000 K, the conductivity of shocked methane is lower than that of hydrogen at the same pressure and temperature (Fig. \ref{fig:R_cond}), suggesting that a significant fraction of the hydrogen is chemically bound. At 5,000–10,000 K, the conductivity of methane converges to that of hydrogen, suggesting that most or all of the hydrogen is liberated, in accord with the microscopic predictions of the EOS model of Sherman \textit{et al.} \citep{Sherman_Militzer_Methane}. A similar analysis of the gas-gun conductivity measurements below 5,000 K \citep{Nellis2001} was interpreted as showing a gradual dissociation process; the present analysis leverages reflectivity data covering the entirety of the transition as well as an experimentally validated EOS and conductivity model for hydrogen at the relevant temperatures.

\begin{figure*}[h!tpb]
    \centering
	\includegraphics[width=0.8\textwidth]{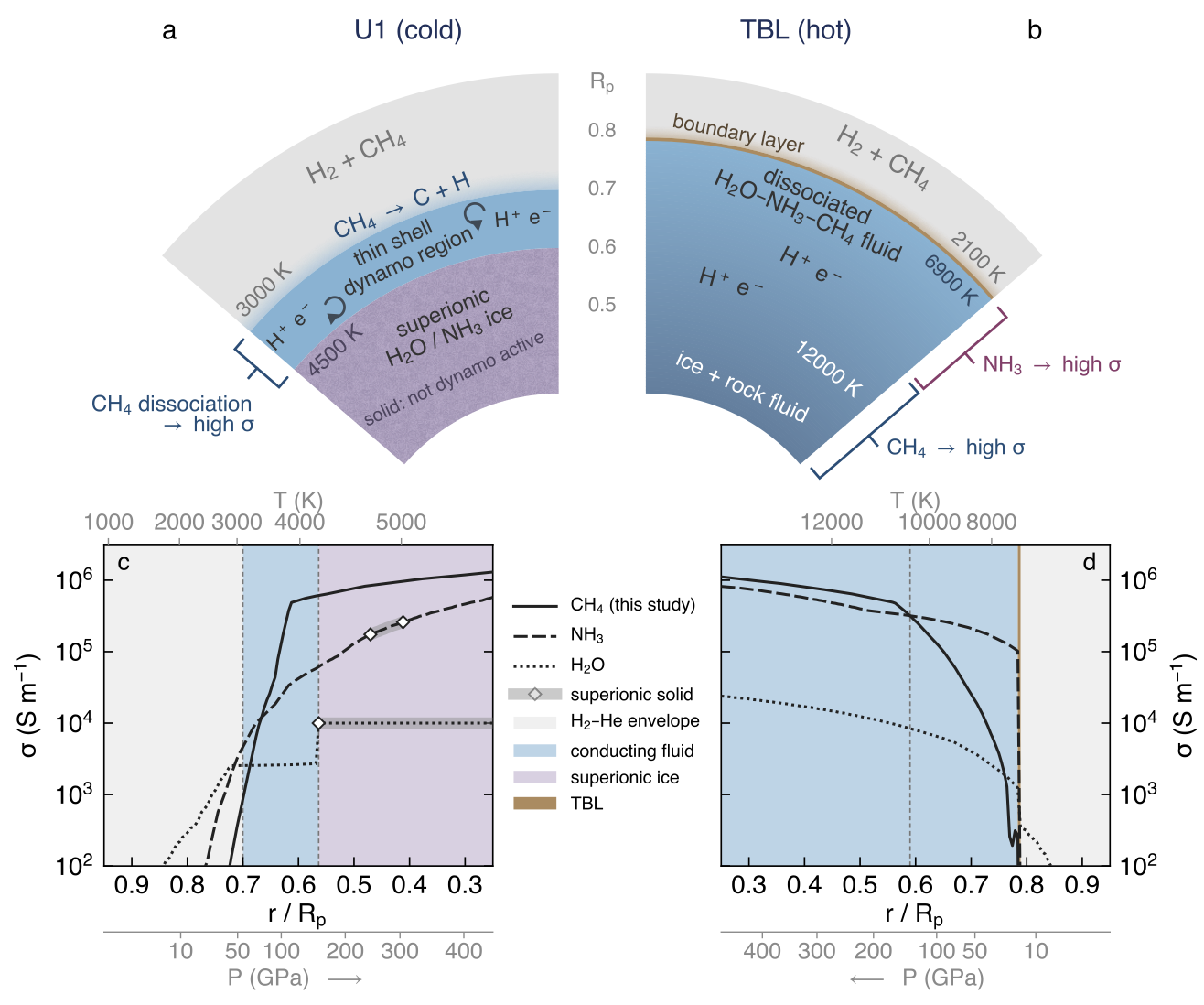} 
	\caption{\textbf{Interior structure and electrical conductivity along cold (U1) and hot (TBL) Uranus profiles.}
\textbf{a,b}, Slices through U1 (\textbf{a}; and the thermal boundary layer (TBL) model U15-III (\textbf{b}; Nettelmann et al.\ 2016), to scale in fractional planetary radius $R_p$.
In U1, CH$_4$ dissociation in a fluid shell above superionic ice (lilac) and can drive a thin-shell dynamo within the blue shaded region.
In TBL, a $\sim$4{,}700~K jump across the boundary layer (tan, $\sim$0.78~$R_p$) leaves a fully fluid, dissociated H$_2$O--NH$_3$--CH$_4$ interior; brackets mark the dominant conductor.
\textbf{c,d},~Electrical conductivity of CH$_4$ (this study, solid), NH$_3$ (dashed)\citep{Hernandez_nh3} and H$_2$O (dotted) \citep{Millot_Water_NPhys} along U1 (\textbf{c}) and TBL (\textbf{d}); shading matches \textbf{a,b}, grey bands with diamonds mark superionic solids, and grey axes give $T$ (top) and $P$ (bottom).
CH$_4$ conductivity dominates the U1 shell below $\sim$0.66~$R_p$ ($\sim$$5\times10^{5}$~S~m$^{-1}$); in TBL, NH$_3$ dominates below the boundary layer ($>10^{5}$~S~m$^{-1}$) until CH$_4$ overtakes it below $\sim$0.59~$R_p$.}
	\label{fig:pie_slice}
\end{figure*}

\gt{Dissociation, however, is only the first of several processes that unfold over a range of timescales. Our ns-scale shock reflectivity measurements are sensitive to C–H bond breaking and hydrogen release, the process that provides free carriers. In contrast, the nucleation of liberated carbon into diamond proceeds on $\mu$s and longer timescales \citep{chen2026, Frost2026} and is not diagnosed here. On planetary timescales, complete demixing is expected to leave behind a hydrogen-rich fluid retaining $\leq$20 at.$\%$ carbon \citep{cheng2023}, no more carbon-rich than methane itself, so equilibration can only shift the fluid conductivity further toward the pure hydrogen limit. On the ns timescale of the present shock experiments, by contrast, carbon phase separation is kinetically limited; our measured values are therefore a lower bound on the conductivity of the fully equilibrated fluid.}

\gt{While the methane EOS model of Sherman, et al. \cite{Sherman_Militzer_Methane} predicts the gradually evolving chemistry at high pressures, the table's Hugoniot curves are systematically discrepant from the existing data below 10,000 K (see Methods).} We therefore construct a quantum-corrected (QC) EOS table by post-processing the DFT calculations of Sherman et al. \cite{Sherman_Militzer_Methane} with a harmonic correction for nuclear quantum effects \citep{Berens_QC, French_Redmer_quantum_effects_2009, Bethkenhagen_nh3_2013} (see Methods) accounting for the zero-point motion of the light nuclei, which brings the tabulated temperatures into better agreement with our measurements and the prior gas-gun data \cite{Radousky_nh3_ch4_synthetic_Uranus} at the moderate-temperature range spanned by planetary interior models (Fig. \ref{fig:PT}). The correction also reconciles the table with the earlier SESAME model \cite{Kerley_ch4_sesame} (Methods), which is expected to be accurate in the low-temperature limit. Because the conductivity rapidly spans several orders of magnitude at the critical temperature range corresponding to the transition (Eqn. \ref{eq:sigma}), an accurate EOS model for methane at planetary pressure-temperature conditions is a prerequisite for generating planetary conductivity profiles. The present QC table for methane is a major improvement in this regard.

\begin{figure*}[t!]
	\centering 
	\includegraphics[width=\linewidth]{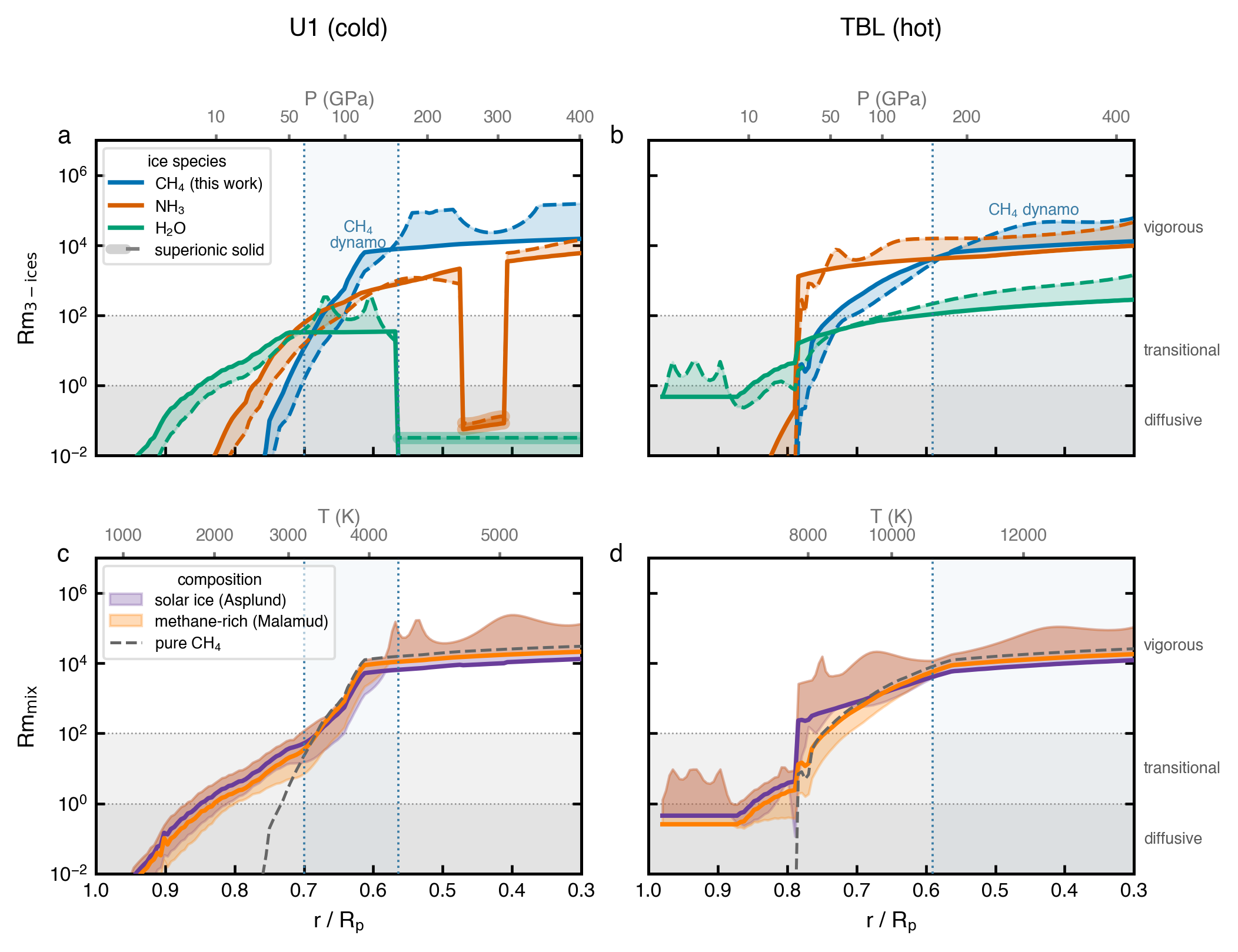}
	\caption{\textbf{Magnetic Reynolds number} $Rm(r)=v_{\mathrm{conv}}\min(L,L_\sigma)\sigma\mu_0$
    (fluid $v_{\mathrm{conv}}=8$ x $10^{-3} ~\mathrm{m\,s^{-1}}$) along the U1 and TBL profiles. \textbf{(a-b)}: the three ices separately---CH$_{4}$ (blue),
    NH$_{3}$ (red), H$_{2}$O (green); bands span the length scales $L=0.1\,R_p$
    and $L_\sigma=|\mathrm{d}\ln\sigma/\mathrm{d}r|^{-1}$. \textbf{(c-d)}: the
    mixed-ice conductivity for solar (purple) and methane-rich (orange)
    compositions, over pure CH$_4$ (dashed). Solar ice mix from Bethkenhagen et al., (2017) based on Asplund et al., (2009) is CH$_{4}$ 0.31; NH$_{3}$ 0.08; H$_{2}$O 0.61 and methane-rich end-member based on
    Malamud 2024 is CH$_{4}$ 0.60; H$_{2}$O 0.40. Background shading marks the
    dynamo regime ($Rm<1$ diffusive, $1$--$100$ transitional, $>100$
    vigorous); shaded lines mark regions with superionic solids, which host no dynamo regardless of $Rm$ (ammonia forms a superionic
    shell in U1, with fluid above and below). The dotted lines enclosing light blue shading demark regions where methane could be generating a dynamo. 
  }
	\label{fig:planet_Rm}
\end{figure*}

With EOS and conductivity models calibrated to the existing measurements, we than evaluated where methane becomes a dynamo-viable conductor inside Uranus (Fig. \ref{fig:pie_slice}). Uranus’s near-zero intrinsic heat flux favors a cold interior \citep{wang2025internal, scheibe2019thermal}, making cold profiles such as U1 the natural baseline; hotter, super-adiabatic interiors such as the  thermal boundary layer (TBL) model remain possible \citep{scheibe2021thermal,vazan2020explaining,neuenschwander2024uranus} and are treated below. Along U1 \citep{Nettelmann_U_N_dichotomy}, our quantum-corrected EOS (Methods) and conductivity model place methane at a conductivity of order $10^5$ S/m by $\sim$ 100–200 GPa (Fig. \ref{fig:planet_Rm} c) — at $\sim$ 0.65 R$_{P}$, and, because the methane and hydrogen melt lines lie well below these temperatures \cite{Hirai2009, Deemyad_h2_melt}, as a conducting fluid rather than a solid. This exceeds the conductivity of the superionic ices (of order $10^3$ S/m) and of synthetic ice-layer mixtures measured under shock (SPM, WEM \cite{guarguaglini_CHON},Fig. \ref{fig:mixture_R}). Notably, those mixtures’ lower reflectivity and conductivity are due to their lower hydrogen content, some of which is trapped in NH$_{3}$ and H$_{2}$O which are either ionic or superionic; given that liberated hydrogen is the dominant carrier, methane has higher conductivity and reflectivity at these conditions.

Mapping the conductivity of the three major ices (H$_{2}$O, CH$_{4}$, NH$_{3}$) onto two end-member profiles shows that the dominant conductor is determined by phase along the cold profile while along the hot profile all three ices remain fluid (Fig. \ref{fig:pie_slice}c, d). Along U1, fluid water and ammonia conduct ionically at shallow depths; with increasing depth, each crosses its melt curve and freezes into a solid (Fig. \ref{fig:planet_TP_profiles}) \citep{Hernandez_nh3, Millot_Water_NPhys}, unavailable for dynamo generation. Methane remains fluid as its melt line lies well below the planetary profile \citep{Hirai2009}, and its dissociation-driven electronic conductivity turns on in this region. If present, methane could thus dominate the conductivity of the deep, fluid, convecting shell. Independently, recent interior models place the Uranus dynamo in this region, below $\sim$ 0.8 R$_{P}$ \citep{morf2024interior,morf2025icy}.

Along the hotter TBL profile, the ices remain fluid at depth, and ammonia's ionic conductivity can exceed methane's per unit volume (Methods, Fig. \ref{fig:planet_TP_profiles}). Two factors nevertheless limit ammonia's role. At the low nitrogen abundance expected from protosolar composition \citep{asplund2009chemical,atreya2020deep,lodders2021relative}, it constitutes only a minor fraction of the ice inventory, and its weighted contribution to the mixture conductivity remains secondary. Moreover, as dissociation proceeds with depth, methane becomes as or more conducting than ammonia even along this hotter profile (Fig \ref{fig:pie_slice} d). A fluid conductor is thus available in both cold and hot end-members, with methane a primary contributor in either case. Indeed, recent work suggests methane may be far from a minor constituent.

Malamud et al., 2024 \citep{malamud2024uranus} showed that methane's abundance in Uranus may be far greater than previously thought, in which case its conduction at depth could be even more consequential. The assumption that Uranus and Neptune are water-rich is difficult to reconcile with the refractory, ice-poor planetesimals from which they likely accreted \citep{teanby2020neptune, fulle2019refractory}. Nor can this discrepancy be resolved simply by increasing the rock fraction; random interior models that match the observed mass, radius, and moment of inertia rarely permit rock to water ratio greater than 2 \citep{podolak2022random} and models fitted to the measured gravity harmonics favor mixed compositions over water-dominated interiors \citep{lin2025interior}. Methane provides an alternative. Produced through reactions between organic-rich refractories and nebular hydrogen, it could make these planets “icy” through methane rather than water, with inferred mass fractions of roughly 10–20 $\%$ or more \citep{podolak2022random,malamud2024uranus}. In such methane-rich interiors, the deep conducting layer identified here would represent a major compositional component; although even at conventional abundances, it remains a dynamo-relevant conductor. The layer itself requires no particular abundance: in mixed- or rock-rich compositions \citep{lin2025interior}, methane remains the fluid conductor of the deep shell wherever it is present, with its dynamo contribution likely scaling with abundance.

Dynamo field generation requires two necessary conditions to be met simultaneously: a medium that is both electrically conducting and convecting as a fluid, with a magnetic Reynolds number $Rm = v_{\rm conv}\,L\,\sigma\,\mu_0$ exceeding a critical value
\cite{soderlund2020underexplored}. The relevant velocity is that of convective overturn and the relevant length scale (L) is the smaller of the shell depth and the conductivity scale height, $\min(L, L_\sigma)$ (See Methods).

Mapping these conductivity profiles to a magnetic Reynolds number identifies where a dynamo can actually operate. Using the convective overturn velocity and the length scale $\min(L, L_\sigma)$ (Methods), $Rm(r)$ for methane exceeds the critical range of $\sim$10–100 in a shell above a dynamo-inert deep interior. On the cold U1 adiabat, the shell is bounded below by freezing, while at the top, Rm decreases outwards (Fig. \ref{fig:planet_Rm} a). In the hotter TBL model, the ices stay fluid, so the stratified boundary near $0.78\,R_U$ imposes a sharp boundary --- dominated by ammonia in the upper region and methane below $\sim$ 0.6 R$_{U}$ (Fig. \ref{fig:planet_Rm} b). These bounds survive in realistic mixtures: treating the three ices by volume-weighted warm-dense-matter mixing rules \citep{kress2009mixing,Bethkenhagen_2017_ice_giants_mixing} (Methods), the mixtures $Rm$ (Fig. \ref{fig:planet_Rm}, c, d) are dominated by methane at lower depths in both models and exceeds the critical R$_{m}$ range over nearly the same shells. In both thermal models this shell lies deeper than the $\sim 0.95\,R_U$ inferred from proposed zonal-wind constraints \cite{soyuer2020constraining},\footnote{These zonal-wind calculations do not take into account the fact that dissipation likely occurs in current sheets, which are not volume filling, and whose thickness decreases with increasing conductivity.} and its outer bound is consistent with recent interior models that place the Uranian dynamo layer between $\sim 0.62$--$0.74\,R_U$ \cite{morf2025icy}.

These regions are where our measurements bear on the dynamo. The high conductivity of the superionic ices is ionic — mobile protons in a crystalline lattice — but it is confined to a solid, which convects far too slowly to sustain a dynamo; Methane's conduction is different in both mechanism and state: its dissociation liberates hydrogen that conducts electrically, and it does so while remaining fluid. The convergence of the methane conductivity to that of pure hydrogen as dissociation completes (Fig. \ref{fig:R_cond}) strongly suggests the liberated hydrogen as the carrier. Methane thus supplies what the superionic picture cannot: a conductor that is simultaneously electronic, of order $10^5$ S/m, and in the convecting fluid state required by a dynamo. 

Our analysis constrain the dynamo-viable layer to $\sim$ 0.7--0.57 $R_{U}$ for the cooler U1 model, while for hotter TBL model it could extend throughout the fluid interior below 0.78 $R_{U}$. The gravity and magnetic-field measurements planned for the recommended Uranus Orbiter and Probe mission \cite{hartman2021planetary} can test these predictions: field morphology and secular variation constrain the depth and thickness of the generating region, while improved gravity harmonics tighten the interior profiles that distinguish the end-member internal profile models.
A methane-rich interior also carries an independent, testable signature: \gt{because the reactions that form the methane consume hydrogen, such models predict helium enrichment relative to the protosolar ratio} \cite{malamud2024uranus}, which the same mission's atmospheric measurements could constrain. 
 
This resolves a question older than the superionic picture. The possibility that hydrogen, rather than ionic species, might provide the conductivity for these dynamos dates to early shock work on hydrogen and synthetic-Uranus mixtures \citep{nellis1988nature}; attention shifted to ionic superionic water as its high-pressure behavior was characterized, but the identity of the fluid convective carrier in the thin shell has never been settled. Our measurements identifies methane dissociation as a possible source for the conducting hydrogen, \gt{with conductivity reaching } $\sim 10^5$ S/m across the polymerization regime. This provides the transport input that interior and dynamo models have lacked — among them recent phase-separation models \citep{militzer2024phase} that invoke a conducting water–hydrogen layer on a cold adiabat \citep{militzer2025ab}, in accord with our cold-profile results.

The results reported here provide the first measurements of the onset of metallic-like optical reflectivity, and hence, high electrical conductivity in methane. The onset of high reflectivity coincides with the previously observed change in the dynamical (pressure-density) Hugoniot variables, tying conductivity to gradual polymerization and dissociation. A temperature-activated conductivity hydrogen dominated mechanism can explain these data together the previous results. Methane is the first of the hydrocarbons characterized at these conditions, and its dissociation products among the strongest candidate conductors of the ice-giant interiors.

\section*{Acknowledgments}  

This material is based upon work supported by the Department of Energy National Nuclear Security Administration under Award Number DE-NA0003856, the University of Rochester, and the New York State Energy Research and Development Authority. Funding for this research was provided by the Center for Matter at Atomic Pressures (CMAP), a National Science Foundation (NSF) Physics Frontiers Center, under Award PHY2020249. Part of this work was conducted under the joint research of the Institute of Laser Engineering, Osaka University, Japan. This material is partially supported  by the Department of Energy, Office of Science, Fusion Energy Sciences under Award No. DE-SC0020340. Part of this work was performed under the auspices of the US Department of Energy by Lawrence Livermore National Laboratory under contract DE-AC52-07NA27344. Part of this work was supported by LLNL LDRD Program No. 19-ERD-031. The VISAR data in this work were analyzed with the LLNL AnalyzeVISAR code. Part of this work was performed as part of the Japan/U.S. Cooperation in Fusion Research and Development. The authors acknowledge the use of AI Gemini and Claude to give quick summaries of the literature, provide feedback on draft structure, coding, and debugging. All analysis scripts were personally inspected before use and all facts were verified against primary or peer-reviewed sources before including them. The authors acknowledge discussion with Mark M. Marley, William B. Hubbard and Ravit Helled. 


\bibliographystyle{apsrev4-2-nourl} 

\bibliography{Bibtex_main.bib}

\section{Methods}
\subsection{Experimental Setup and Data}

\begin{figure}[t!]
	\centering 
	\begin{tabular}{c}
		(a) \includegraphics[width=.9\linewidth,
		keepaspectratio]{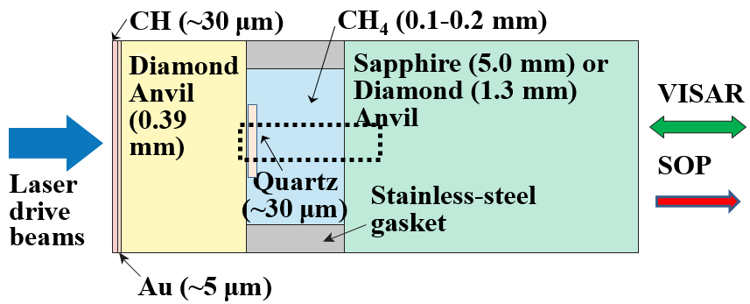} \\
		(b) \includegraphics[width=.9\linewidth, keepaspectratio]{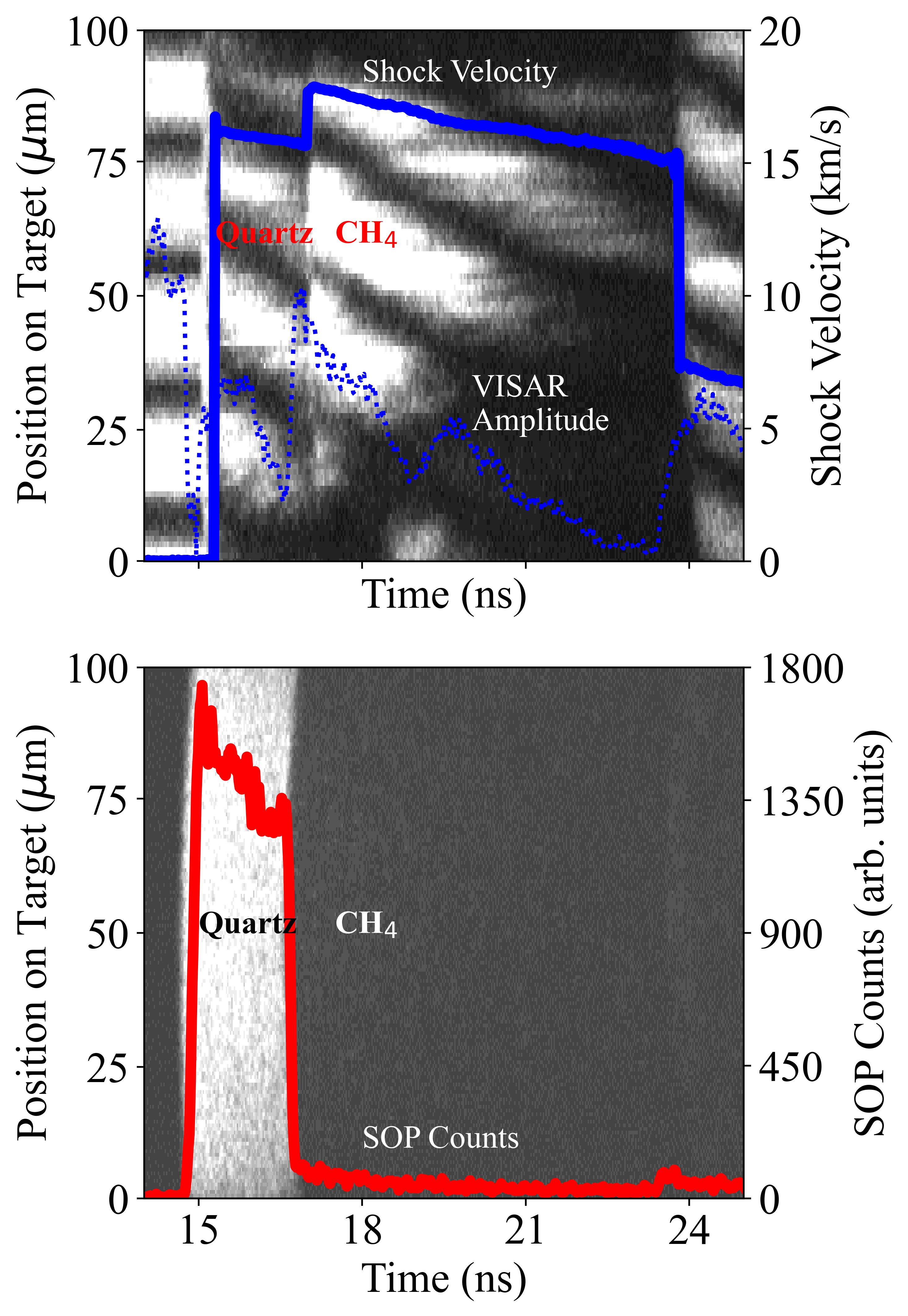} 
		\\
	\end{tabular} 
	\caption{(a): Diamond-anvil cell target assembly. The drive lasers hit the outer side of the diamond anvil on the left, driving a shock wave through the diamond anvil, quartz plate, and sample chamber, while the optical diagnostics probe the experiment through the transparent anvil on the right. 
	(b): VISAR and SOP streak camera images for Omega 60 shot 64356, and the resulting lineouts of shock velocity, VISAR fringe amplitude (used to determine the reflectivity) and self-emission. The VISAR image is acquired across the spatial extent of the quartz as shown by the dashed rectangle. The self-emission is similarly collected over the spatial extent of the target and imaged onto the slit of a second streak camera as a function of time, showing the evolution of temperature at the shock front as the shock passes through the target.}
	\label{fig:target}
\end{figure}

The details of the target preparation have been described previously \cite{Tabak_ch4_P_rho, Tabak_DAC_paper}. Methane samples were precompressed in diamond-anvil cells to a range of initial densities between $\sim0.44$ g/cm$^3$ (near the cryogenic liquid density 0.42 g/cm$^3$) to $\sim$0.56 g/cm$^3$ (corresponding to static pressures of $\sim$0.3-1 GPa). The static pressure and thickness of each target were measured using ruby fluorescence and white light interferometry. The diamond cell was shock-compressed using laser-driven shocks to pressures of $\sim$70-400 GPa. Velocity interferometry \cite{Celliers_VISAR, Celliers_VISAR_2023, Tabak_ch4_P_rho} and optical pyrometry \cite{Gregor_SOP} (Fig. \ref{fig:target}) tracked the shock front as it transited the methane layer. A quartz plate in the pressure chamber was used as a material reference for impedance matching, reflectivity, and thermal emission \cite{Knudson2009_qtz, Knudson_Desjarlais_sio2_release, Desjarlais_etal_updated_qtz_Hug, Brygoo_quartz_2015}, which allowed a complete determination of the equation of state (pressure, density, temperature), as well as reflectivity. 

\begin{table}[h!]
	\begin{tabular}{cccc}
		\hline
		Facility & Shot Number & T (K) & R \\
		\hhline{====}
 		OMEGA 60 & 64353 & 38,800(4,300) & 0.49(0.06)\\
 		OMEGA 60 & 64356 & 7,100(440) & 0.43(0.08) \\
 		OMEGA 60 & 69338 & 54,000(10,000) & 0.38(0.08) \\
 		OMEGA 60 & 69339 & 26,900(1,700) & 0.42(0.03) \\
 		GEKKO-XII & 36738 & 10,260(460) & 0.36(0.06) \\
 		OMEGA EP & 33725 & 11,500(300) & 0.42(0.02) \\
 		OMEGA EP & 33727 & 4,200(330) & 0.1(0.03) \\
 		OMEGA EP & 33728 & 4,400(400) & 0.025(0.003) \\
 		OMEGA EP & 33730 & 11,600(400) & 0.42(0.03) \\
 		OMEGA 60 & 101059 & 11,400(750) & 0.43(0.06) \\
 		\hline 
	\end{tabular}
\caption{Temperature and reflectivity measurements from the present experiments. The additional equation of state data (pressure-density) as well as further details on the target metrology and experimental setup have been described previously \cite{Tabak_ch4_P_rho}. Uncertainties are given in parentheses. The experiments were performed at the OMEGA 60/OMEGA EP (Rochester, NY, USA) and GEKKO-XII (Osaka, Japan) high power laser facilities.}
\label{table:data_table}
\end{table}

Table \ref{table:data_table} reports the temperature and reflectivity results of the present experiments based on the velocity interferometry and optical pyrometry measurements as part of the precompressed shock experimental platform \cite{Tabak_DAC_paper}. 

\subsection{Hugoniot Reflectivity Results for Planetary Ices and their Mixtures}

\begin{figure}[t!]
	\centering 
	\includegraphics[width=\linewidth]{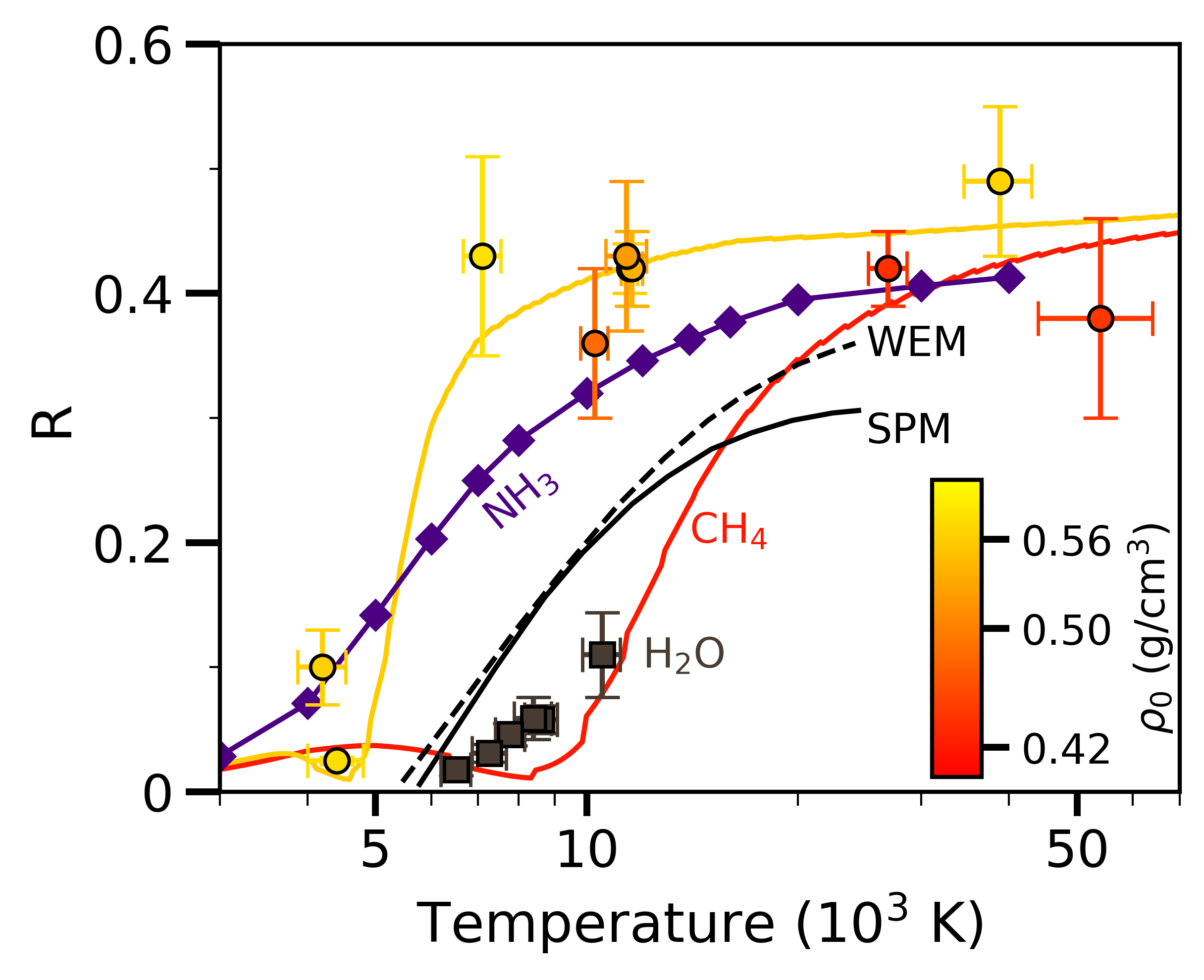}
	\caption{The reflectivity of shocked methane (circles, color-coded to initial density as in Fig. \ref{fig:R_cond}) to shock data on water-ethanol mixtures (dashed) and the water-ethanol-ammonia synthetic planetary mixture (SPM) (solid) \cite{guarguaglini_CHON}, which experience the metallization transition at higher temperatures, indicating that methane is the dominating conducting species inside planets. Reflectivity calculations on shocked ammonia \cite{Hernandez_nh3} and measurements on shocked water \cite{Millot_Water_NPhys} support this conclusion.}
	\label{fig:mixture_R}
\end{figure}

The Hugoniot reflectivity results for planetary ices and mixtures are shown in Fig. \ref{fig:mixture_R}: the present methane data are compared to the Hugoniot reflectivity of shocked ammonia \cite{Hernandez_nh3}, precompressed shocked water \cite{Millot_Water_NPhys}, as well as water-ethanol mixtures and the water-ethanol-ammonia synthetic planetary mixture (SPM) results from Ref. \cite{guarguaglini_CHON}. The Hugoniot curves of these materials span different pressure-temperature conditions. Nonetheless, the methane Hugoniot pathways span lower pressures at a given temperature than those of the water and ammonia-containing systems. Assuming the typical trend of reflectivity increasing with pressures, as shown by the methane shock data themselves, this plot indicates that methane would attain high reflectivities ($\sim$0.3-0.4 at lower temperatures on the P-T conditions of the other Hugoniot pathways than those other materials. This indicates that methane has higher electrical conductivity than water or ammonia at planetary conditions. A more rigorous comparison of these materials is achieved by fitting global conductivity models to the data, as discussed below. 

\subsection{Conductivity Modeling of Methane, Hydrogen, Ammonia, and Water; EOS Modeling of Ammonia and Water}
We fit a global model for electrical conductivity (as a function of density and temperature) to the reflectivity data on methane as follows. 

First, DC conductivity was assumed to follow the functional form
\begin{equation}
\sigma_{\mathrm{DC}}=\sigma_0 f \exp[-E_g/(2k_B T)],
\label{eq:sigma}
\end{equation}, where $E_g=B(1-\rho/\rho_m)$ and $E_g$ is set to 0 if $\rho\geq\rho_m$. $f$ is set to 1 for $\rho<\rho_m$ and $(\rho/\rho_m)^2$ for $\rho\geq\rho_m$. This functional form reflects the expected exponential rise in conductivity at the gradual metallization transition. $\sigma_0$, $B$, and $\rho_m$ are fitting parameters. The exponent in $f$ for high values of $\rho$ was arbitrarily set to 2 to reflect the further increase of conductivity even as the "metallic" range of several $10^5$ S/m is attained (likely due to progressing ionization of the carbon atom). We note that for constant ionization and dissociation, Ioffe-Regel scattering would imply a $2/3$ power scaling with the mass density. Once the DC conductivity is calculated at a given density and temperature, the microphysics is determined by assuming Drude behavior as follows. 

Once $\sigma_{\mathrm{DC}}(\rho,T)$ is calculated, the ionization $z=$number of free electrons per CH$_4$ is sampled to find the value such that $\sigma_{\mathrm{DC}}(\rho,T)=n_e e^2 \tau/m_e$, where $n_e$ is the electron number density, $e$ is the elementary charge, $m_e$ is the electron mass, and $\tau$ is determined based on the electron Fermi velocity and Ioffe-Regel scattering \cite{Celliers_He_DAC}. The ion (scatterer) density is expressed in terms of the parameter $s=n_i / n_\mathrm{CH_4}$, where $n_i$ is the ion number density (and similarly the electron density is $n_e=zn_\mathrm{CH_4}$. For each sampled value of $z$, we set $s(z)=\min(z,4)+1$, i.e. ionization is tied to dissociation. Thus, the Drude expression is a function of only $z$ and the microphysics is determined by finding the correct value of $z$ to reproduce the prescribed $\sigma_\mathrm{DC}$ given by the macroscopic exponential expression. $z$ was allowed to vary between 0 and 8 since the inner carbon shell is unlikely to be ionized at these temperatures. 

\begin{figure}[t!]
	\centering 
	\includegraphics[width=\linewidth]{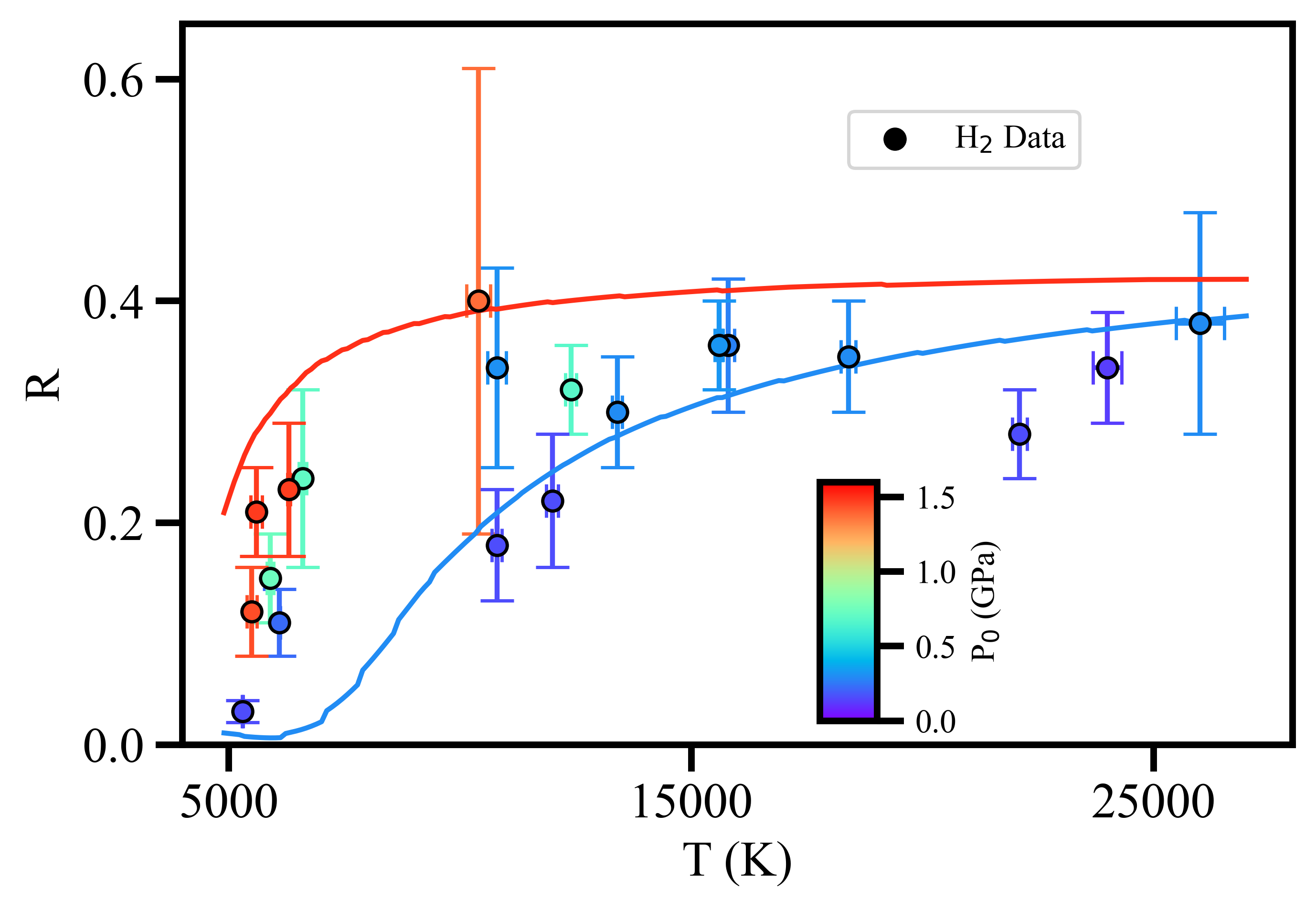}
	\caption{Pure hydrogen shock reflectivity data (points) \cite{Loubeyre_H2_DAC, Brygoo_quartz_2015} and the global conductivity model developed in this work, evaluated along two representative Hugoniot curves. The Hugoniot curves were computed based on the hydrogen EOS of Chabrier, et al. \cite{Chabrier_2019}.}
	\label{fig:h2_R_model}
\end{figure} 

Once $n_e, \tau$ are determined, the AC conductivity at the VISAR probe frequency $\omega$ was determined as 
\begin{equation}
\sigma_\mathrm{opt}=\frac{\sigma_{\mathrm{DC}}}{1-i\omega\tau},
\label{eq:sigma_opt}
\end{equation}
and the resulting complex dielectric constant was calculated as 
\begin{equation}
\epsilon(\omega)=n_{b}^2 + \frac{i \sigma_{\mathrm{opt}}}{\omega\epsilon_0}.
\label{eq:epsilon}
\end{equation}
$n_b=1+(n_s (\rho)-1)(1-\min(1,\sigma_{\mathrm{DC}}/\sigma_0))$
is an estimate of the bound electron density contribution that interpolates between an extrapolation of $n_s(\rho)$, a fit to static data on methane's refractive index vs. density \cite{Tabak_ch4_P_rho, Olson_ch4_cryo_index, Li_ch4_Brillouin, Shimizu_ch4}, and the expected value of 1 in the case of full ionization.

The AC conductivity is then used to calculate the reflectivity based on the Fresnel equation 
\begin{equation}
R=|\frac{\sqrt{\epsilon}-n_0}{\sqrt{\epsilon}+n_0}|^2,
\label{eq:Fresnel}
\end{equation}
where $n_0$ is the refractive index of the pre-compressed sample \cite{Tabak_ch4_P_rho, Olson_ch4_cryo_index}. This connects the frequency-dependent conductivity model to the reflectivity measurements. 

This global model model was successfully constrained to the present methane reflectivity data, with the following resultant values: $\sigma_0=4.8\cdot10^5$ S/m, $B=13$ eV, $\rho_m=1.8$ g/cm$^3$.

In addition, individual Drude models were fit to each methane EOS-reflectivity datum as follows. The models were implemented in a similar way to prior work \cite{Celliers_water_shock, Loubeyre_H2_DAC}. To preserve generality, two versions of the model were implemented and used to determine the error bar: one in which the bound contribution $n_b$ was estimated by extrapolating the low-density refractive index vs. density relation for methane \cite{Tabak_ch4_P_rho, Olson_ch4_cryo_index, Li_ch4_Brillouin, Shimizu_ch4} with $s=1$, and another with $n_b=1$ and $s=5$. The former corresponds to no dissociation, while the latter represents the limiting case of full dissociation. (For the lowest pressure shot only, the $n_{b}=1$ version was rejected because the resulting difference from the known index of the initial statically precompressed methane already led to a reflectivity higher than the observed value of several percent). In either case $z$, the only free parameter, was tuned to match the observed reflectivity with the same Fresnel equation as above. The two models agreed well within a factor of $\sim$2 and were used to bracket the inferred DC conductivity of methane (Fig \ref{fig:R_cond}). This calculation was reasonably consistent with the global model described above. The ionization $z$ inferred from these individual models is consistent with a gradual dissociation process that is complete at the highest densities studied, and moreover implies that the outer shell of carbon is partially ionized as well. $z$ was found to increase with density even at the highest temperatures studied, in accord with the choice of a stronger density power scaling than $2/3$ in the global model as discussed above.

The existing pure hydrogen DAC shock reflectivity data \cite{Loubeyre_H2_DAC, Brygoo_quartz_2015} are closest in P-T to the present methane data, so these experiments were used to constrain a conductivity model for pure hydrogen to compare to methane (Figs. \ref{fig:R_cond}, \ref{fig:h2_R_model}). The approach was similar to the global model for methane described above, except the relation between $s$ and $z$ was appropriately adapted to the differing chemistry as $s(z)=z+0.5(1-z)$. The bound contribution was estimated in an analogous way by interpolating with the static data on the refractive index of hydrogen \cite{Dewaele_2003_DAC}. For hydrogen we obtained the values $\sigma_0=3.4\cdot10^5$ S/m, $B=4.8$ eV, and $\rho_m=0.60$ g/cm$^3$. The hydrogen is likely fully ionized at the highest temperatures studied, so the exponent in $f$ was set to $2/3$ for the expected density scaling in a minimum metal with constant ionization. We note that the hydrogen shock DAC shock data do not attain the fit value of $\rho_m$ (and the domain of the power scaling). However, that regime is attained at the PT conditions of the present methane data. 

\begin{figure}[t!]
	\centering 
	\includegraphics[width=\linewidth]{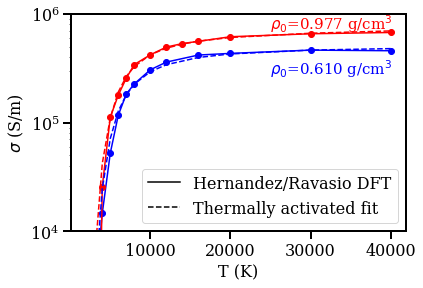}
    \includegraphics[width=\linewidth]{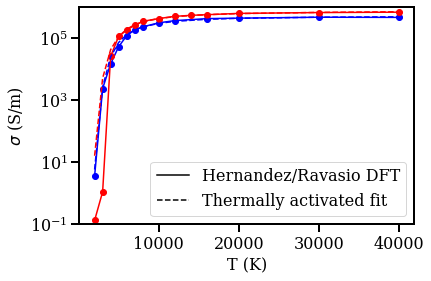}
	\caption{Ammonia DFT conductivity calculations of Refs. \cite{Ravasio_nh3_metallization, Hernandez_nh3}, and the thermally activated fit described in the text.}
	\label{fig:nh3_sigma_model}
\end{figure} 

For the electrical conductivity of ammonia, we fit the published DFT calculations of electrical conductivity along two Hugoniot curves \cite{Ravasio_nh3_metallization, Hernandez_nh3}. We used eqn. \ref{eq:sigma}, setting $E_g=B(1-\rho/C)+D/(k_B T)$ (as in the previous fits $E_g$ is not allowed to be negative and is set to 0 when that occurs in the given expression), and we arbitrarily set $f=(\rho/C)^{1.5}$ for $\rho\geq C$ and $f=1$ otherwise. The fitting procedure resulted in: $\sigma_0=5.0\cdot10^5$ S/m, $B=1.5$ eV, $C=2.4$ g/cm$^3$, and $D=0.56$ eV. This fit managed to reasonably represent (Fig. \ref{fig:nh3_sigma_model}) the existing conductivity calculations (where applicable we took the electronic conductivity rather than the ionic) \cite{Ravasio_nh3_metallization, Hernandez_nh3} above $10^4$ S/m, which includes the conditions of the actual reflectivity data \cite{Ravasio_nh3_metallization, Hernandez_nh3}. Intriguingly, the DFT calculations imply that (the electronic contribution to) the Hugoniot conductivity vs. temperature plots has a crossing at low T. A detailed investigation of DFT calculations at these conditions is beyond the scope of this work. 

The EOS table of Ref. \cite{Bethkenhagen_nh3_2013} was used to determine the density-temperature evolution of NH$_3$ along the planetary adiabats and calculate the resulting conductivity of pure NH$_3$ at those P-T conditions (Fig. \ref{fig:nh3_sigma_model}. We found it necessary to extrapolate beyond the published calculations to cover all P-T conditions of interest. To be precise, the published isotherms at 2-10 kK, inclusive, were expanded by extrapolating the pressure and specific internal energy at the additional densities of 3.5, 4, 4.5, and 5 g/cm$^3$. The pressure was calculated by linearly extrapolating the quantity $P/\rho$ along each isotherm. The specific energy was linearly extrapolated direclty along each isotherm. Finally, an additional 20,000 K isotherm was calculated by linearly extrapolating the pressure and specific energy along each isochore, including the extrapolated points up to 5 g/cm$^3$. (The 8 and 10 kK isotherms were used for the linear extrapolation). The table was $not$ extrapolated to densities below 0.5 g/cc since the expected electrical conductivity of NH3 is minuscule at the corresponding PT states inside planets, so formally the density was set to 0.5 g/cc at very shallow depths in the profiles. 

Finally, for the electrical conductivity of water at planetary conditions, we leveraged existing EOS, electrical conductivity, and optical reflectivity results (Refs. \cite{Celliers_water_shock, Millot_Water_NPhys} and references therein, and the AQUA EOS table of Ref. \cite{haldemann_aqua_h2o_eos}). We developed a global model for electrical conductivity that consists of two regimes. First, for PT conditions above the melt curve (as given by Ref. \cite{Millot_Water_NPhys}), the conductivity was calculated by summing an ionic and electronic contribution. The ionic contribution was sufficiently well represented with a simplified thermally activated form, 
\begin{equation} 
\sigma_i=\sigma_{0,i}\exp[-B(1-\rho/C)/(k_B T)],
\label{eq:sigma_water}
\end{equation}
where as usual the exponent is not allowed to be negative (and set to 0 when that occurs in the calculation). The ionic fit resulted in $\sigma_{0,i}=2.6\cdot10^3$ S/m, $B=$2.6 eV, and $C=2.2$ g/cm$^3$. The electronic contribution was implemented using the thermally activated semiconductor fit reported by Ref. \cite{Celliers_water_shock}. Since Ref. \cite{Celliers_water_shock} did not specify its determination of ion density $N_i$ (part of the Ioffe-Regel scattering timescale calculation), we neglected dissociation and took $N_i$ to be the number density of H$_2$O. Below the melt curve, the conductivity was set to a constant value of $10^4$ S/m to benchmark the expected electrical conductivity of the superionic phase. 

\subsection{Quantum Corrections to methane's equation of state}
\begin{figure}[t!]
	\centering 
	\includegraphics[width=\linewidth]{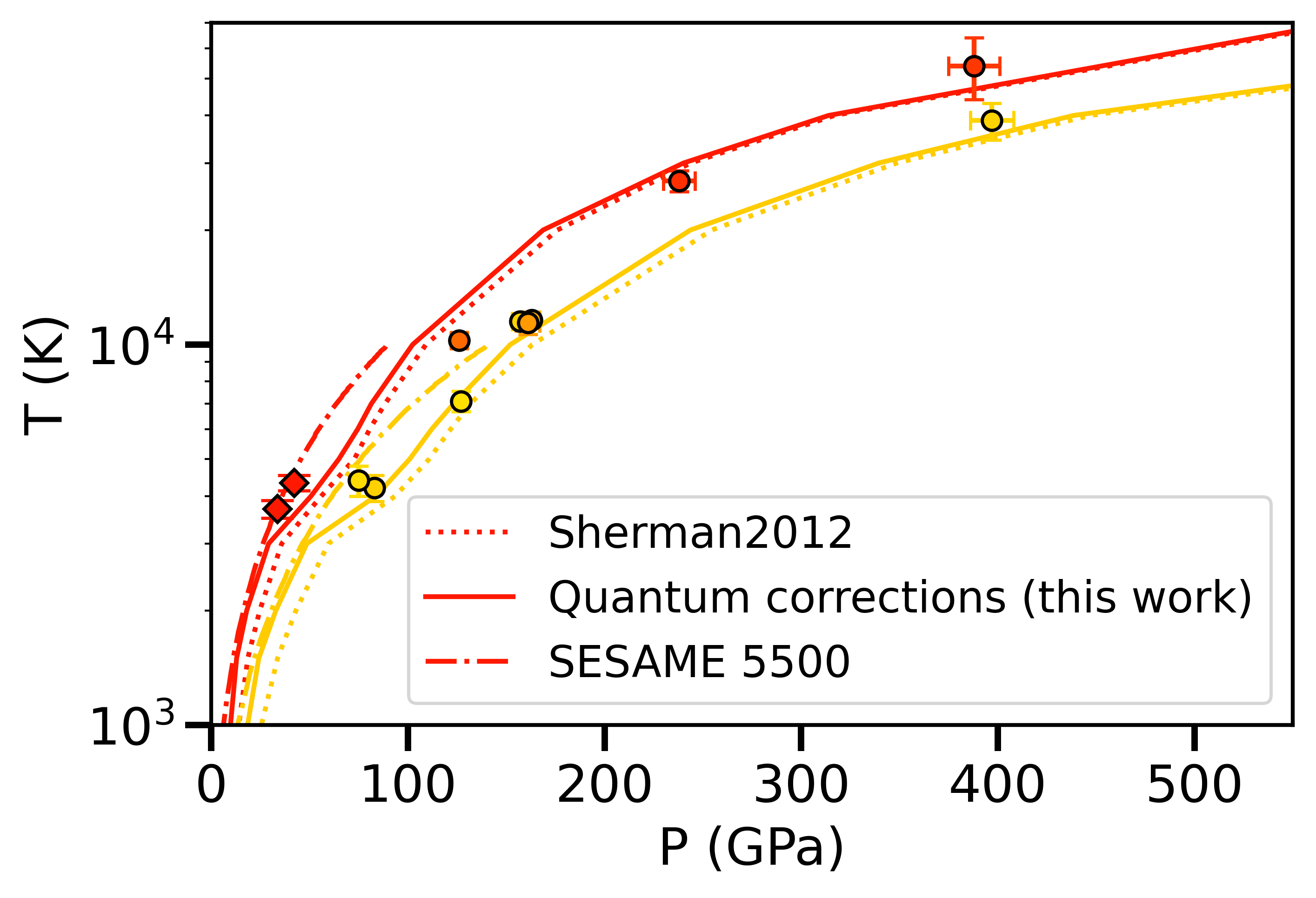}
	\caption{Equation of state models for methane in temperature-pressure space. The present quantum corrections (QC) are shown in solid lines, along with the original table of Sherman, et al., labeled Sherman2012 \cite{Sherman_Militzer_Methane}, and SESAME 5500 \cite{Kerley_ch4_sesame}. The QC table and SESAME 5500 agree in temperature up to 3-4 kK, when dissociation commences. In addition to the present data (circles), prior gas-gun temperature measurements \cite{Radousky_nh3_ch4_synthetic_Uranus} are shown with blue diamonds. (The pressure in the two gas-gun experiments was determined based on the then-current gas-gun Hugoniot measurements of Nellis, et al. \cite{Nellis1981} shown in Fig. \ref{fig:eos_Us_Up_comparison}, which did not measure temperature. Both gas-gun datasets were at the cryogenic initial density of 0.42 g/cm$^3$.}
	\label{fig:eos_PT_comparison}
\end{figure} 

Finite-temperature DFT-MD treats the ions classically, neglecting nuclear quantum effects on the ionic motion which have a significant impact on the caloric equation-of-state of many systems. Previous work on water \cite{Berens_QC, French_Redmer_quantum_effects_2009} and ammonia \cite{Bethkenhagen_nh3_2013} has shown that a post-process scheme based on the harmonic oscillator can be used to include the quantum effects on the energy (and pressure). In this work this quantum correction was evaluated using the method outlined in Ref \cite{Bethkenhagen_nh3_2013} and takes the form of a spectrum-weighted frequency integral where the spectrum is the DFT-MD vibrational density of states, obtained from the simulations by Fourier-transforming the velocity autocorrelation functions of each ion species (C,H) and the weight consists of a term adding the quantum statistical energy of a harmonic oscillator and subtracting the classical energy for each frequency interval.

\begin{figure}[t!]
	\centering 
	\includegraphics[width=\linewidth]{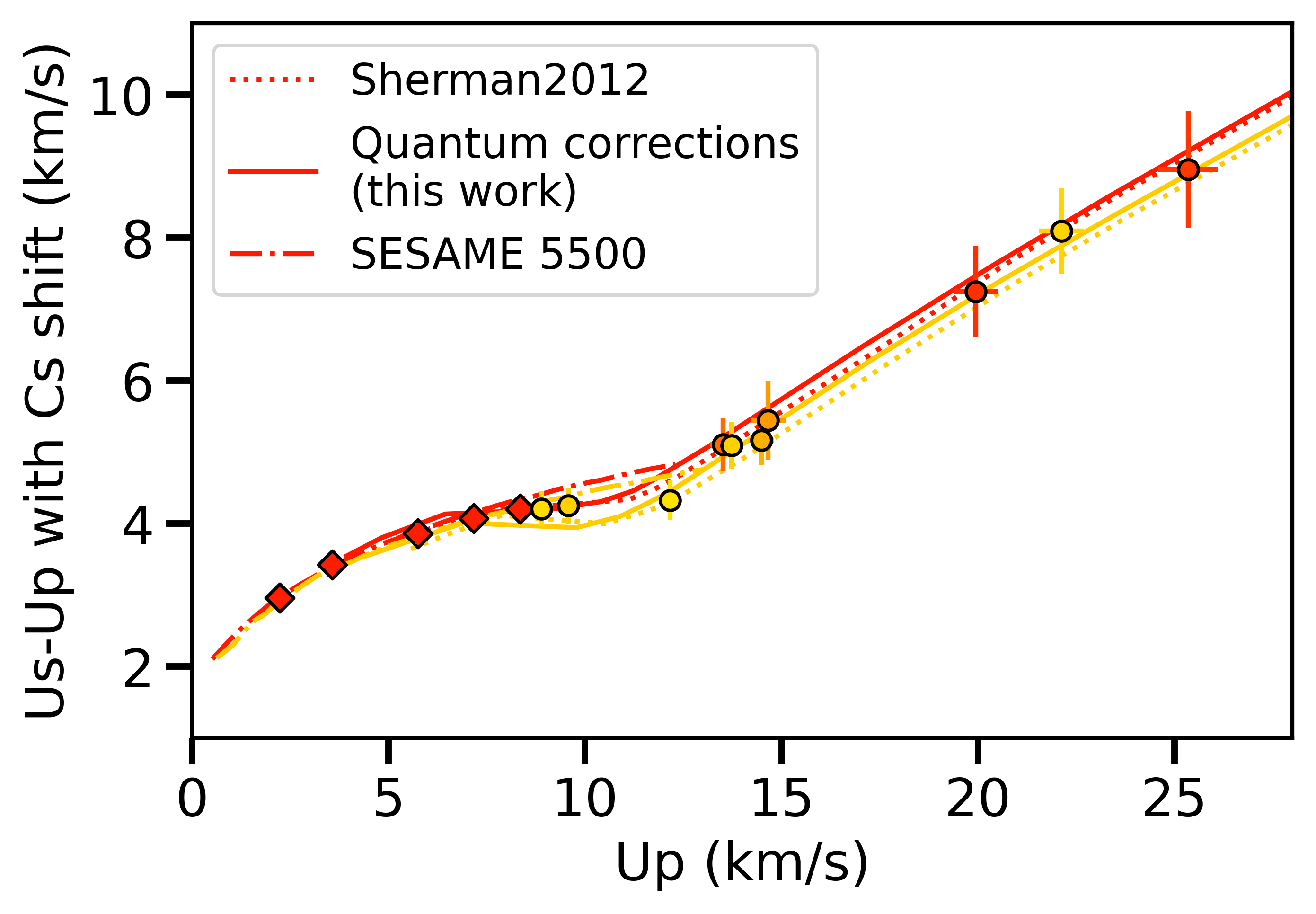}
	\caption{Equation of state models for methane in Us-Up vs. Up space (right). The blue diamonds are from a gas-gun dataset distinct from the one on Fig. \ref{fig:eos_PT_comparison}. The other points and curves and all color-coding is identical to that of Fig. \ref{fig:eos_PT_comparison}. The QC table is in reasonable agreement with the Hugoniot measurements as is the original EOS table of Sherman, et al. \cite{Sherman_Militzer_Methane}.}
	\label{fig:eos_Us_Up_comparison}
\end{figure}

\begin{figure}[t!]
	\centering 
	\includegraphics[width=\linewidth]{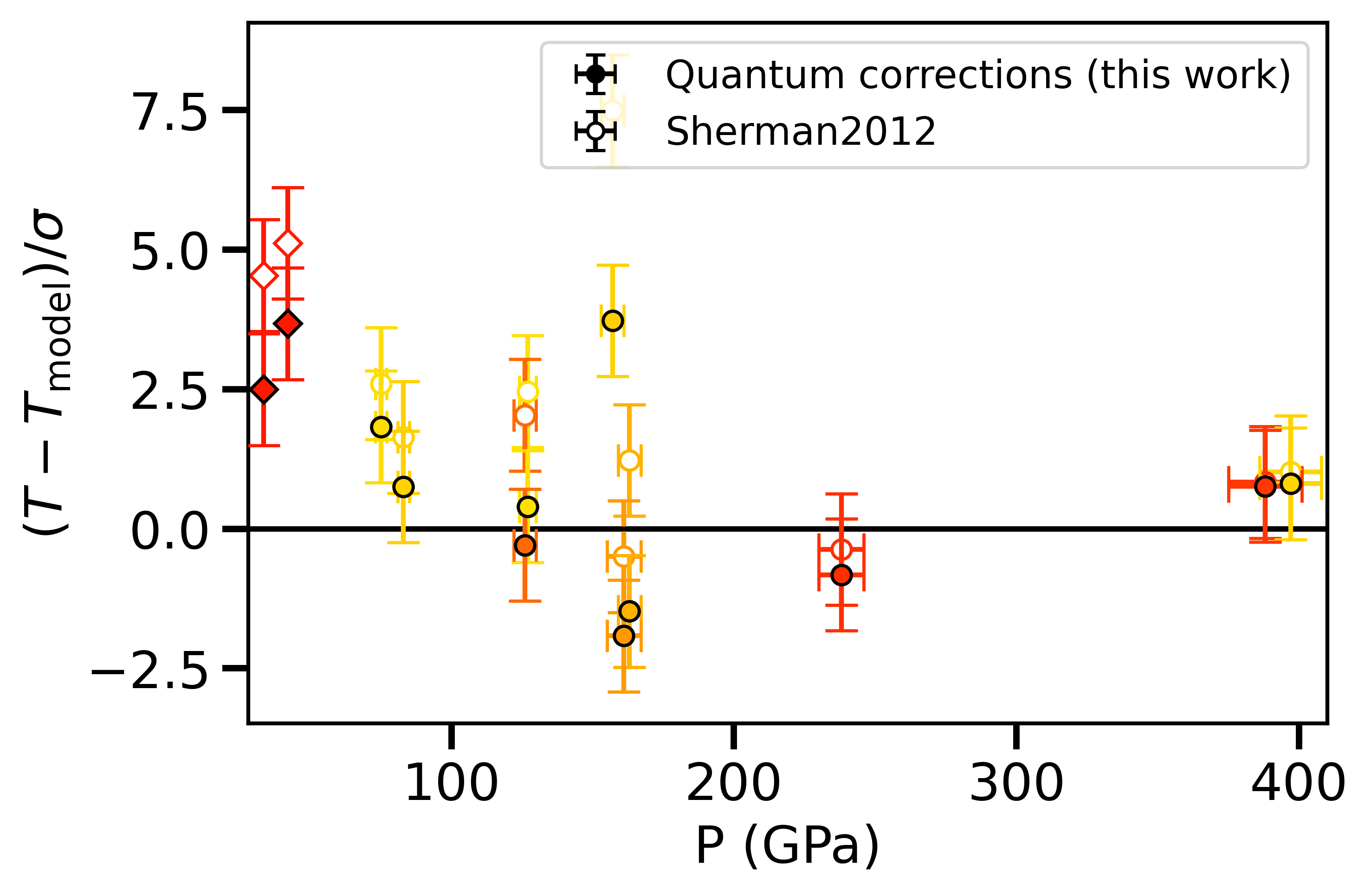}
	\caption{Deviation of the EOS models' temperature at a given pressure from the data, for both the original Sherman, et al. table \cite{Sherman_Militzer_Methane} (open markers) and the present QC (closed markers). The gas-gun pyrometry measuremetns of Radousky, et al. \cite{Radousky_nh3_ch4_synthetic_Uranus} are shown with diamonds. Data are color-coded to initial density as in previous figures.}
	\label{fig:eos_deviations}
\end{figure}

The resulting quantum corrected (QC) EOS table is in better agreement (Figs. \ref{fig:eos_PT_comparison}, \ref{fig:eos_Us_Up_comparison}, \ref{fig:eos_deviations}) with the present EOS measurements and more closely follows the SESAME 5500 model \cite{Kerley_ch4_sesame} at low temperatures. With increasing temperature, the data and QC table depart from SESAME 5500 in pressure-temperature as dissociation commences and proceeds. Both the QC table and the original table \cite{Sherman_Militzer_Methane} reasonably agree with the Hugoniot shock velocity vs. particle velocity data. Previous work \cite{Goldman_Reed_Fried_ch4_quantum_corrections, Qi_Reed_ch4_quantum_corrections} has also investigated quantum corrections to the Hugoniot temperature based on the prior gas-gun pyrometry data \cite{Radousky_nh3_ch4_synthetic_Uranus}.

For the planetary profile calculations, we used the existing QC calculations at 300-7,000 K. These were combined with the Sherman et al. calculations at T$>$7,000 K to make a complete table. Following a similar approach to the treatment of the ammonia EOS, the 10,000 K and 20,000 K isotherms (in the regime where the original Sherman et al. EOS is used) were expanded to higher densities by linearly extrapolating $P/\rho$ and the specific energy. This ultimately determined an EOS table covering all the relevant conditions. For the planetary conductivity calculations, densities below 0.42 g/cm$^3$ were not considered, i.e. the table was $not$ extrapolated to lower densities since that regime is below the region of interest to deep planetary interiors.

\subsection{Planetary conductivity profiles and magnetic Reynolds number}
\begin{figure}[t!]
	\centering 
	\includegraphics[width=\linewidth]{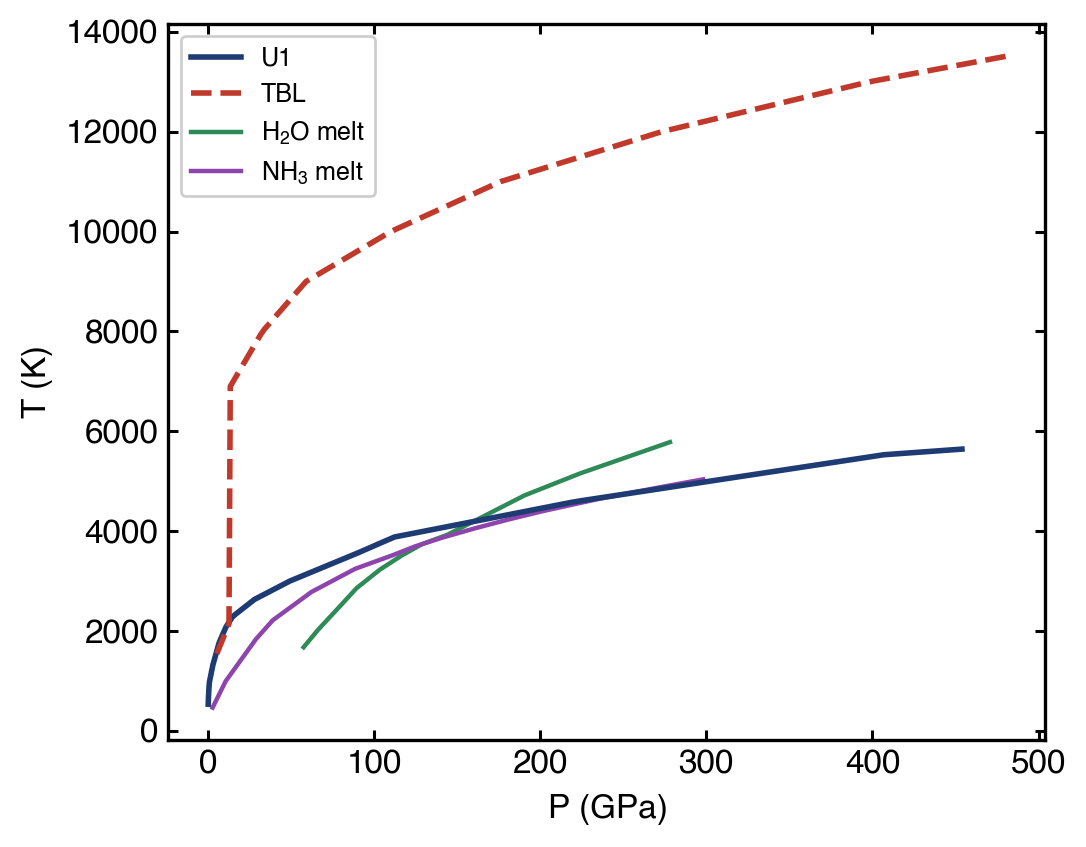}
	\caption{Temperature as a function of pressure for the two end-member internal profiles for Uranus from \citet{Nettelmann_U_N_dichotomy} and the melt curves for water and ammonia. U1 is a relatively cool adiabatic model while TBL includes a thermally insulated boundary layer at the top of the mantle that traps interior heat, leading to a substantially hotter interior.}
	\label{fig:planet_TP_profiles}
\end{figure}

\paragraph{Interior profiles:}
We use two Uranus structure models: the adiabatic model U1 and a hotter thermal-boundary-layer (TBL) model U15-III \cite{Nettelmann_U_N_dichotomy} (Fig. \ref{fig:planet_TP_profiles}). Each provides P(r), T(r), and per-ice mass density along r/R$_{p}$. All three ices are evaluated at every depth.

\paragraph{Conductivity mixing:}
We extend the conductivity from the pure ices to a mixture using the
additive-volume law \cite{hamel2011signature} for the density and a volume-weighted
average for the conductivity \cite{kress2009mixing}. At each radius, the bulk mass fractions $x_i$ are converted to volume fractions using the local
per-species densities,
\begin{equation}
  \phi_i(r) = \frac{x_i/\rho_i(r)}{\sum_j x_j/\rho_j(r)},
  \qquad
  \sigma_{\rm mix}(r) = \sum_i \phi_i(r)\,\sigma_i(r).
  \label{eq:sigma_mix}
\end{equation}
Because methane is the least dense component, its volume fraction exceeds its mass
fraction. Superionic (solid) components are excluded from the mixture, since solid-state flow is too slow to sustain a dynamo regardless of their high ionic
conductivity. Consequently, below the water and ammonia melt curves the mixture
conductivity is dominated by methane, the last ice to remain fluid. Two bulk
composition models bracket the range: The first is a solar-composition ice mix
 [C:N:O 4:1:7] by number, \citet{asplund2009chemical}. Following Bethkenhagen et al. (2017), we put all C, N and O into CH$_4$, NH$_3$ and H$_2$O, which gives CH$_4$:NH$_3$:H$_2$O = 0.31:0.08:0.61 by mass. The second is a methane-rich case based on Malamud et al.\ (2024), whose interior contains at least $\sim$10\% CH$_4$ by mass (up to $\sim$20\% in rock-rich models). We adopt CH$_{4}$:NH$_{3}$:H${_2}$O = 0.6:0:0.4 by mass as a methane-rich end-member, neglecting NH$_{3}$, a minor ($\sim$ 0.08 \%) component of the solar-composition ice. 

Electrical conductivity need not mix as linearly
as the equation of state, which the additive approximation reproduces to a few
percent when the components share a phase \cite{Bethkenhagen_2017_ice_giants_mixing};
segregation in particular can alter mixture transport \cite{hamel2011signature}. We
therefore treat Eq.~\ref{eq:sigma_mix} as a baseline; the depth at which methane
becomes the dominant carrier is robust across our mixing scheme.
 
\paragraph{Magnetic Reynolds number:}
The magnetic Reynolds number is
\begin{equation}
\begin{split}
\mathrm{Rm}(r) &= v_{\rm conv}\,\min\!\big(L,\,L_\sigma\big)\,\sigma(r)\,\mu_0,\\
L_\sigma &= \left| \frac{\mathrm{d}\ln\sigma}{\mathrm{d}r} \right|^{-1},
\end{split}
\label{eq:rm}
\end{equation}
where $v_{\rm conv}=[0.1]~\mathrm{m\,s^{-1}}$ is the convective overturn velocity, $\mu_0$ is the vacuum permeability, and $L = 0.1\,R_p$.
The two length-scale choices limit the calculation. We obtain $L_\sigma$ by
differentiating $\ln\sigma$ within each phase segment (a smoothing spline on the
 profile grid), preserving phase-boundary steps while suppressing
finite-difference noise (See spread in Rm plots, solid to dashed lines). 
This $Rm(r)$ is best interpreted as the ratio of advection to diffusion terms in the induction equation before any potential dynamo sustains a steady-state. Once the dynamo sustains the magnetic field in a steady-state, the ratio of the advection term (which includes both growth and turbulent diffusion) to the dissipation term approaches unity. 

A region is dynamo-viable only where the medium is a
convecting fluid \emph{and} $Rm$ so defined,  exceeds the critical value for shell dynamos, of
order $10$--$100$ \citep{stevenson2003planetary}. 
We compute $Rm(r)$ for each pure ice and for the
mixture, on both the U1 and TBL profiles.

\paragraph{Convective velocity estimate.}
The convective velocity $v_{\mathrm{conv}}$ entering the magnetic Reynolds
number is poorly constrained in Uranus. For the fluid region, we adopt
$v_{\mathrm{conv}}=8\times10^{-3}\ \mathrm{m\,s^{-1}}$, the Uranus estimate
reported by Starchenko, 2013 \cite{starchenko2013transport}.

For context, a simple mixing-length scaling gives
\begin{equation}
 F_B=\frac{\alpha g q_{\mathrm{conv}}}{\rho c_p},\qquad
 v_{\mathrm{MLT}}\sim(F_B\ell)^{1/3},
\end{equation}
where $q_{\mathrm{conv}}$ is the convective heat flux, $\alpha$ is the thermal
expansion coefficient, $g$ is gravitational acceleration, $\rho$ is density,
$c_p$ is specific heat capacity, and $\ell$ is the mixing length. The
mixing-length estimate neglects the direct effects of rotation and magnetic
forces. Rotating-dynamo simulations provide alternative velocity scalings,
including that of Christensen and Aubert \cite{christensen2006scaling}.
Neither approach establishes a rigorous upper or lower bound for Uranus.

We adopt Starchenko estimate as the convective velocity for fluid layers in the magnetic Reynolds number calculation. Since $\mathrm{Rm}\propto v_{\mathrm{conv}}$ for fixed conductivity and magnetic length scale, a different assumed velocity rescales $\mathrm{Rm}$ without changing the radial conductivity profile. It could,
however, shift the radius at which a chosen critical $\mathrm{Rm}$ is crossed. The same fluid $v_{\mathrm{conv}}$ is applied to the U1 and TBL profiles.
In steady state the heat flux through any shell is
$q(r)=L_{\mathrm{int}}/4\pi r^2$, independent of the interior temperature,
and convective velocities scale only as $q^{1/3}$--$q^{1/2}$
\cite{christensen2006scaling}, so even a threefold higher flux beneath the
thermal boundary layer changes $\mathrm{Rm}$ by less than a factor of 1.7.

For superionic ice we assume solid-state creep. Boundary-layer theory at
fixed heat flux \cite{turcotte2002geodynamics} gives
\begin{equation}
 v_{\mathrm{solid}} \sim D\left(\frac{\alpha g q}{c_p\,\eta}\right)^{1/2},
 \label{eq:vsolid}
\end{equation}
with $D$ the layer thickness and $\eta$ the creep viscosity. We adopt
$\eta=2\times10^{19}$~Pa\,s, below Earth's lower-mantle value of
$\sim10^{21}$~Pa\,s \cite{karato2008deformation}, which yields
$v_{\mathrm{solid}}\approx1\times10^{-7}$~m\,s$^{-1}$ and convective
stresses $\tau\sim\eta v_{\mathrm{solid}}/D\lesssim1$~MPa.

Published superionic viscosities do not apply to this regime. Green--Kubo
values ($\sim$mPa\,s) do not describe large-scale flow, because the
superionic phase sustains a finite shear stress and deforms only by creep
\cite{stixrude2021thermal}. The dislocation-glide viscosities of
$10^{1}$--$10^{10}$~Pa\,s reported by \citet{matusalem2022} require stresses
above a threshold of 400--800~MPa \cite{hull2011introduction}, at least
$10^{2}$ times larger than convective stresses.

The conclusion does not depend on the choice of $\eta$. Combining
$\mathrm{Rm}=v L\sigma\mu_0$ \citep{davidson2014mhd} with
Eq.~\ref{eq:vsolid}, solid-state flow reaches a given $\mathrm{Rm}$ only if
$\eta\lesssim\eta_{\mathrm{req}}=(\alpha g q D^2/c_p)(\mu_0\sigma L/\mathrm{Rm})^2$
(Table~\ref{tab:etareq}). Dynamo-relevant $\mathrm{Rm}\gtrsim10$ needs
$\eta\lesssim10^{8}$--$10^{14}$~Pa\,s, far below creep viscosities.

\begin{table}[ht!]
\centering
\caption{Required viscosity, $\eta_{\mathrm{req}}$ (Pa\,s) for $L=0.1\,R_{\mathrm{U}}$,
$D=5\times10^{6}$~m, $q=0.14$~W\,m$^{-2}$.}
\label{tab:etareq}
\begin{tabular}{cccc}
\hline
$\sigma$ (S\,m$^{-1}$) & $\mathrm{Rm}=1$ & $\mathrm{Rm}=10$ & $\mathrm{Rm}=100$ \\
\hline
$10^{3}$ & $2\times10^{12}$ & $2\times10^{10}$ & $2\times10^{8}$ \\
$10^{4}$ & $2\times10^{14}$ & $2\times10^{12}$ & $2\times10^{10}$ \\
$10^{5}$ & $2\times10^{16}$ & $2\times10^{14}$ & $2\times10^{12}$ \\
\hline
\end{tabular}
\end{table}

\end{document}